\pdfoutput=1
\documentclass[11pt,a4paper]{article}

\usepackage[T1]{fontenc}
\usepackage[utf8]{inputenc}
\usepackage[english]{babel}
\usepackage{mathptmx}
\usepackage{microtype}
\usepackage[a4paper,textwidth=17.1cm,textheight=24.0cm,centering]{geometry}

\usepackage{amsmath}
\usepackage{amssymb}
\usepackage{bm}
\usepackage{graphicx}
\usepackage{booktabs}
\usepackage{xcolor}
\usepackage{setspace}
\usepackage[format=plain,justification=justified,singlelinecheck=false,%
            font=small,labelfont=bf,labelsep=period]{caption}
\usepackage[super,sort&compress,comma]{natbib}

\usepackage[hidelinks]{hyperref}

\graphicspath{{./}}
\hypersetup{
  pdftitle={Transport closures for charged porous materials},
  pdfauthor={Ankur Gupta, Karthik R. Narasimhan}
}

\begin{document}

\begin{center}
{\LARGE\bfseries Transport closures for charged porous materials\par}
\vspace{1.2em}
{\large Ankur Gupta$^{a,b,c,\ast}$ and Karthik R. Narasimhan$^{d,e,\ast}$\par}
\vspace{0.9em}
\begin{minipage}{\textwidth}\centering\small
$^{a}$~Department of Chemical and Biological Engineering, University of Colorado Boulder, Boulder, Colorado 80309, USA.\\
$^{b}$~Department of Applied Mathematics, University of Colorado Boulder, Boulder, Colorado 80309, USA.\\
$^{c}$~Materials Science and Engineering Program, University of Colorado Boulder, Boulder, Colorado 80309, USA.\\
$^{d}$~Department of Computer Science, Princeton University, Princeton, New Jersey 08544, USA.\\
$^{e}$~Princeton Language and Intelligence, Princeton University, Princeton, New Jersey 08544, USA.\\[3pt]
$^{\ast}$~E-mail: \texttt{ankur.gupta@colorado.edu}; \texttt{karthikn@princeton.edu}
\end{minipage}
\end{center}
\vspace{1.0em}

\begin{center}
\begin{minipage}{0.94\textwidth}
\noindent\textbf{Abstract.}\ Charged porous materials are central to electrochemical energy storage, membrane separations, subsurface transport, and biological tissues, among other systems. In these media, three-dimensional pore geometry and connectivity span multiple length scales alongside nonlinear coupling among fluid, ionic, and electrostatic transport. As a result, connecting nano- and microstructure to macroscopic properties via explicit Onsager closures has remained elusive. Here, we address this challenge by combining large-scale GPU finite-element simulations with asymptotic and dimensional analysis. We perform over 850 three-dimensional continuum simulations spanning 48 periodic architectures (random packings, bicontinuous gyroids, and hierarchical networks) alongside blind tests on four real X-ray tomograms (rocks, beads, and a battery cathode). Across this entire library, transport organizes into five regimes governed by two dimensionless length ratios and the Dukhin number. We provide semi-analytical closure expressions that predict the full Onsager matrix across several orders of magnitude; while the two-lengthscale separation is validated computationally, the closures also reproduce sandstone and nanoporous-membrane trends from the literature. We demonstrate how these closures can be used for electrode inverse design, subsurface rock characterization, and plant xylem transport, opening new avenues for engineering charged porous media.
\end{minipage}
\end{center}
\vspace{1.2em}

\section*{Introduction}

Charged porous materials saturated with electrolyte solutions are central to redox flow batteries and supercapacitors,\cite{fornercuenca2019,simon2020} capacitive desalination and ion-selective membranes,\cite{suss2012,porada2013,post2007,logan2012,siria2013,kamcev2016} electrokinetic energy harvesting,\cite{vanderheyden2007,bocquet2010} subsurface rock sensing,\cite{pride1994,revil1997} and living tissues including articular cartilage, bone canalicular networks, glomerular membranes, and plant xylem pit membranes.\cite{frank1987,weinbaum1994,deen2001,zwieniecki2001} Whenever a charged pore wall contacts an electrolyte, counterions accumulate and co-ions deplete inside an electrical double layer (EDL) whose thickness is set by the Debye length $\lambda_{\rm D}$. Because pressure gradients, concentration gradients, and electric fields all act on this charged interfacial layer, fluid flow, salt diffusion, and electric current become coupled inside every pore: applying a voltage drives fluid flow, pushing fluid generates an electric current, and salt gradients induce both flow and voltage.\cite{bocquet2010,newman2004} Predicting macroscopic transport from three-dimensional nano- and microstructure is essential for balancing selectivity against permeability in membranes,\cite{kitto2024} inferring hydraulic permeability from borehole electrokinetic logs,\cite{pride1994} and separating electrokinetic drag from tissue mechanics in biology, among a multitude of other applications.\cite{frank1987,zwieniecki2001}

The core physical complexity is that water and ions probe different features of three-dimensional pore space. Viscous fluid avoids tight constrictions and flows preferentially through the widest connected paths, whereas mobile counterions reside near solid walls and therefore depend primarily on the wall surface area surrounding the fluid. Because of this multiscale coupling, existing theory has developed across three largely separate areas. For uncharged porous media, classical effective-medium relations, including Darcy's law,\cite{darcy1856} Kozeny--Carman permeability,\cite{kozeny1927,carman1937} Bruggeman tortuosity,\cite{bruggeman1935,newman1962,newman2004} dynamic pore-length scaling,\cite{johnson1986} and cross-property bounds,\cite{torquato2002} connect three-dimensional geometry to bulk flow and conduction but omit surface charge. Conversely, single-pore electrokinetic theories resolve fluid--ion coupling across Debye lengths by building on Gouy--Chapman--Stern double layers,\cite{helmholtz1879,gouy1910,chapman1913,stern1924} Helmholtz--Smoluchowski slip,\cite{smoluchowski1903} surface conduction,\cite{bikerman1933} Donnan exclusion,\cite{teorell1935,meyer1936} and coupled capillary transport.\cite{rice1965,gross1968,fair1971,prieve1984,peters2016,delevie1963,biesheuvel2010} However, these single-pore models collapse the porous medium onto one uniform pore radius. Efforts to bridge into three dimensions have established thin-EDL electroosmotic limits,\cite{overbeek1952,morrison1970,cummings2000} unit-cell simulations,\cite{coelho1996,gupta2008} empirical rock-conduction models,\cite{revil1997,revil2004} pore-network approximations,\cite{alizadeh2017a,alizadeh2019,henrique2024,obliger2014} and formal periodic homogenization.\cite{looker2006,moyne2006,allaire2010,schmuck2015} Yet each of these three-dimensional approaches remains restricted in scope: analytical limits hold only for thin double layers, empirical and pore-network models rely on simplified geometries or case-specific fits, and direct simulations or periodic homogenization must be re-solved numerically from scratch for every new pore structure and salinity.

Here, we address this gap by combining large-scale three-dimensional continuum simulations with dimensional analysis and asymptotic scaling. Iterating between three-dimensional pore fields and analytical limits isolates five physical transport regimes and yields an explicit, thermodynamically consistent two-lengthscale Onsager closure. The resulting expressions evaluate in under a millisecond and generalize directly to multi-ion electrolytes. (Details of the AI-assisted computational and verification workflow are summarized in the Use of AI tools section.)

\section*{Model and three-dimensional simulations}

Near equilibrium, a charged porous medium saturated with a binary monovalent electrolyte responds linearly to macroscopic gradients of pressure ($-\nabla p^*$), mean ionic chemical potential ($-k_{\rm B}T\nabla\ln c_0$), and electric potential ($-\nabla\Phi^*$). These driving forces produce superficial fluid velocity $\langle u_x^* \rangle$, excess total-ion flux $J_s^* = \langle j_{+,x}^* + j_{-,x}^* - 2 c_0 u_x^* \rangle$, and electric current density $J_e^* = e\langle j_{+,x}^* - j_{-,x}^* \rangle$ through a $3 \times 3$ macroscopic Onsager conductance matrix $\mathbf{L}^*$,\cite{onsager1931,gross1968,schmuck2015}
\begin{equation}
\begin{pmatrix}
\langle u_x^* \rangle \\
J_s^* \\
J_e^*
\end{pmatrix}
=
\begin{pmatrix}
L_{00}^* & L_{01}^* & L_{02}^* \\
L_{10}^* & L_{11}^* & L_{12}^* \\
L_{20}^* & L_{21}^* & L_{22}^*
\end{pmatrix}
\begin{pmatrix}
-\nabla p^* \\
-k_{\rm B} T \nabla \ln c_0 \\
-\nabla \Phi^*
\end{pmatrix},
\label{eq:onsager_macro}
\end{equation}
where asterisks denote dimensional quantities, $k_{\rm B}T$ is the thermal energy, $e$ is the elementary charge, and $c_0$ is the bulk salt number concentration. The diagonal entries govern short-circuit hydraulic permeability ($L_{00}^* = K_{\rm sc}/\eta$, where $\eta$ is fluid viscosity), effective salt diffusivity ($L_{11}^*$), and ionic conductivity ($L_{22}^* = \sigma_{\rm eff}$). The off-diagonal entries govern diffusioosmosis ($L_{01}^* = L_{10}^*$), electroosmosis and streaming current ($L_{02}^* = L_{20}^*$), and migration--diffusion coupling ($L_{12}^* = L_{21}^*$).

To determine $\mathbf{L}^*$ from first principles, we consider a periodic representative volume element (RVE) of volume $V_{\rm RVE}$. It is partitioned into a fluid pore space $\Omega_{\rm f}$ of volume $V_{\rm f}$ (giving porosity $\varepsilon = V_{\rm f}/V_{\rm RVE}$) and an impermeable, electrically insulating solid phase $\Omega_{\rm s}$ ($\epsilon_{\rm s}/\epsilon_{\rm f} \to 0$) meeting at the pore wall $\Gamma_{\rm w}$. For an incompressible, isothermal, dilute Newtonian 1:1 electrolyte with constant viscosity $\eta$, permittivity $\epsilon_{\rm f}$, and ion diffusivities $D_+$ and $D_-$, creeping flow obeys the Stokes equations with an electrical body force,
\begin{equation}
\nabla \cdot \mathbf{u}^* = 0, \qquad
\eta \nabla^2 \mathbf{u}^* - \nabla p^* - e(c_+^* - c_-^*)\nabla \phi^* = \mathbf{0},
\label{eq:stokes_dim}
\end{equation}
electrostatics obeys Poisson's equation,
\begin{equation}
-\epsilon_{\rm f} \nabla^2 \phi^* = e(c_+^* - c_-^*),
\label{eq:poisson_dim}
\end{equation}
and steady ion conservation obeys the Nernst--Planck equations,
\begin{equation}
\nabla \cdot \mathbf{j}_\pm^* = 0, \qquad
\mathbf{j}_\pm^* = \mathbf{u}^* c_\pm^* - D_\pm \left( \nabla c_\pm^* \pm \frac{e}{k_{\rm B} T} c_\pm^* \nabla \phi^* \right),
\label{eq:np_dim}
\end{equation}
where $\mathbf{u}^*$ is local fluid velocity, $p^*$ is pressure, $\phi^*$ is electrostatic potential, and $c_\pm^*$ and $\mathbf{j}_\pm^*$ are cation and anion concentrations and fluxes. On the pore wall $\Gamma_{\rm w}$ (with outward normal $\mathbf{n}$ pointing from fluid into solid), we apply no-slip ($\mathbf{u}^* = \mathbf{0}$) and zero ion penetration ($\mathbf{n} \cdot \mathbf{j}_\pm^* = 0$). For wall electrostatics, we consider three standard boundary conditions: fixed potential ($\phi^* = \zeta^*$), fixed surface charge ($\epsilon_{\rm f}\,\mathbf{n}\cdot\nabla\phi^* = \sigma_{\rm s}^*$), and Stern capacitance ($\phi^* + \lambda_{\rm S}\,\mathbf{n}\cdot\nabla\phi^* = \zeta^*$, with Stern thickness $\lambda_{\rm S}$). Although we write Eqs.~\eqref{eq:onsager_macro}--\eqref{eq:np_dim} for a binary monovalent electrolyte for brevity, both the governing framework and the resulting closure extend directly to arbitrary multi-ion mixtures, as shown later in this work and in the Supplementary Information (SI).

To compute $\mathbf{L}^*$ from first principles for any three-dimensional pore structure, we first solve the nonlinear Poisson--Boltzmann equation for the equilibrium double layer inside the pore space. We then solve the linearized form of Eqs.~\eqref{eq:stokes_dim}--\eqref{eq:np_dim} separately under a unit macroscopic pressure gradient, concentration gradient, and electric field, and volume-average the resulting fluid and ion fluxes to assemble all nine entries of $\mathbf{L}^*$. To perform these calculations at scale, we built a custom GPU-accelerated finite-element solver and validated it against smooth body-fitted finite-element benchmarks (DOLFINx) and an independent CPU reference solver (SI Section~S2). Because each column of $\mathbf{L}^*$ comes from a separate driving-force solve, verifying dimensionless Onsager symmetry ($L_{ij} = L_{ji}$, satisfied to better than $10^{-9}$) and strict positive definiteness provides a variational consistency check on every simulation, while mesh accuracy is verified independently against smooth curved benchmarks (SI Sections~S2--S3).

Using this solver, we generated 853 converged three-dimensional simulations spanning 48 periodic pore architectures, together with blind tests on four real open-access X-ray micro- and nano-CT tomograms (Berea sandstone, Ketton limestone, a glass beadpack,\cite{mosser2017} and a Li-ion battery cathode\cite{tang2025}). The periodic library covers canonical pore geometries, synthetic digital rocks and fibrous media, bicontinuous minimal surfaces, and strongly heterogeneous bimodal and constricted networks across all three wall boundary conditions and both symmetric and asymmetric ion diffusivities ($D_r = D_+/D_- \in \{1.0, 0.35, 0.15\}$). Throughout the main simulation sweeps, we set the electrokinetic P\'{e}clet number to $\mathrm{Pe}_0 = \epsilon_{\rm f}(k_{\rm B}T/e)^2/(\eta D_-) = 0.5$, representative of aqueous monovalent salts at $298\,\mathrm{K}$ ($\mathrm{Pe}_0 \approx 0.25$--$0.50$), while using exact electrolyte-specific values in all experimental and biological comparisons.

\section*{Five transport regimes and experiments}

\begin{figure}[p]
\centering
\includegraphics[width=\textwidth,height=0.74\textheight,keepaspectratio]{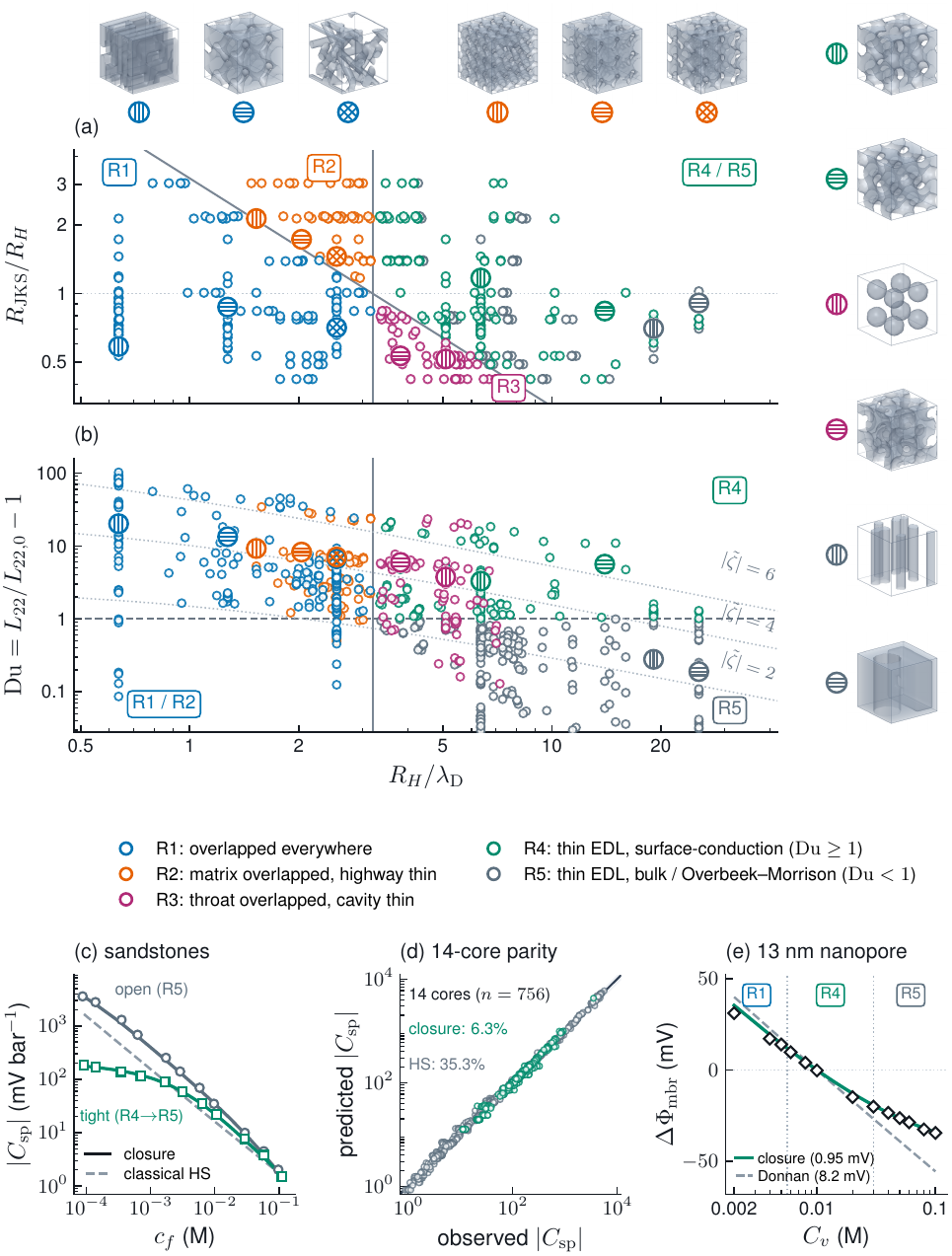}
\caption{\textbf{Five-regime operating maps and laboratory benchmarks.} (a--b)~Operating maps across 853 three-dimensional simulations spanning 48 pore geometries, three wall models, and symmetric or asymmetric diffusivities. Double-layer overlap boundaries in (a) and the surface-conduction crossover $\mathrm{Du} = 1$ in (b) partition transport into regimes R1--R5 (legend); dotted lines trace reference fixed-potential curves, and hatched circles match twelve operating states to the surrounding pore renderings. (c--d)~Streaming-potential coupling $|C_{\rm sp}|$ measured in aqueous NaCl across 14 sandstone cores by Walker \& Glover.\cite{walker2018} In (c), classical Helmholtz--Smoluchowski theory (dashed) predicts a single geometry-independent line, whereas our closure (solid) captures both the rising open core (F1D, R5) and the low-salinity plateau in the tight core (F3Q, R4--R5). Panel (d) shows predicted versus observed $|C_{\rm sp}|$ across all 14 cores ($n = 756$), colored by R4 and R5. (e)~Diffusion potential $\Delta\Phi_{\rm mbr}$ across a $13\,\mathrm{nm}$ $\mathrm{TiO}_2$-coated alumina membrane by Gelde et al.,\cite{gelde2021} where our closure (solid, single fitted surface charge) tracks the transition from overlapped R1 through R4 to R5 missed by ideal Donnan theory (dashed).}
\label{fig:1}
\end{figure}

Three length scales organize coupled transport across arbitrary three-dimensional pore topologies. First is the Debye screening length, $\lambda_{\rm D} = \sqrt{\epsilon_{\rm f} k_{\rm B} T / (2 e^2 c_0)}$, which sets double-layer thickness. Second is the hydraulic radius, $R_H = 2 V_{\rm f}/S_{\rm w}^{\rm smooth}$, where $S_{\rm w}^{\rm smooth}$ is the smooth pore-wall surface area (SI). Because $R_H$ compares fluid volume against total wall area, it weights fine, high-area pores where double-layer counterions accumulate. Third is the permeability-based dynamic radius, $R_{\rm JKS} = \sqrt{8 K_0 F}$, motivated by Johnson--Koplik--Schwartz scaling\cite{johnson1986} and defined from uncharged hydraulic permeability $K_0$ and electrical formation factor $F$ (bulk divided by uncharged effective conductivity; SI). On a straight circular cylinder of radius $a$, the two pore radii coincide ($R_H = R_{\rm JKS} = a$). Real three-dimensional porous media break this degeneracy in opposite directions: wide parallel highways embedded in a fine nanopore matrix yield $R_{\rm JKS} > R_H$, whereas narrow throats linking wide cavities in series yield $R_{\rm JKS} < R_H$. Achieving strong, mechanically connected contrasts in $R_{\rm JKS}/R_H$ is difficult in two dimensions, where a connected fluid network cannot coexist with a connected solid scaffold and slit-like flow scales more weakly with pore width than circular three-dimensional necks.

Together with $R_H$ and $R_{\rm JKS}$, two additional uncharged descriptors capture pore-space connectivity: the active percolating porosity $\varepsilon_a$ (excluding dead-end pores) and the active tortuosity $\tau_a = \varepsilon_a F$. Importantly, all four uncharged geometric descriptors can be measured directly using standard laboratory techniques, namely porosimetry ($\varepsilon_a$), high-salinity conductivity ($F$), Darcy flow ($K_0$), and three-dimensional tomography ($S_{\rm w}^{\rm smooth}$; noting that gas adsorption measures microscopic rough area rather than smooth wall area). As detailed by Buckingham $\Pi$ dimensional analysis in SI Section~S4, compressing three-dimensional geometry into these four scalars reduces the problem to a compact set of dimensionless groups. Rather than relying on a single uniform pore size, this two-lengthscale description organizes coupled transport around two intuitive physical questions (Fig.~\ref{fig:1}a--b).

The first question asks \emph{where double layers overlap across the pore space}. Whether a pore is overlapped or thin is determined from a preset overlap criterion (for instance, where the centerline electrostatic potential falls below a fixed fraction of the wall value), whose exact threshold depends on the wall boundary condition (SI). Applying this criterion separately to $R_H/\lambda_{\rm D}$ (vertical boundary) and $R_{\rm JKS}/\lambda_{\rm D}$ (diagonal boundary) divides the $(R_H/\lambda_{\rm D}, R_{\rm JKS}/R_H)$ plane into four quadrants (Fig.~\ref{fig:1}a). However, geometrically thin double layers do not guarantee negligible surface conduction. This raises the second question: \emph{when double layers are thin everywhere, does electric current ride mainly along the charged walls or through the neutral pore interior?} This balance is measured by the Dukhin number, $\mathrm{Du} = L_{22}^*/L_{22,0}^* - 1$, defined as the excess wall conductance relative to the uncharged bulk conductance $L_{22,0}^*$ (a positive measure of excess wall current whenever counterions are not much slower than co-ions at weak wall charge; SI Section~S3). Because counterions accumulate strongly near charged walls, surface conduction can still dominate ($\mathrm{Du} \ge 1$) even when double layers are geometrically thin. Splitting the thin-EDL region at $\mathrm{Du} = 1$ in the $(R_H/\lambda_{\rm D}, \mathrm{Du})$ plane (Fig.~\ref{fig:1}b) therefore organizes charged porous media into five operating regimes:
\begin{enumerate}
\item \textit{R1: overlapped everywhere} (blue): double layers span all pores, producing high ionic conduction and strong counterion selectivity alongside heavy viscous drag. This regime is typical of ion-exchange membranes, nanoporous desalination and reverse-electrodialysis barriers, and sub-$10\,\mathrm{nm}$ clay interlayers where high selectivity is required.
\item \textit{R2: matrix overlapped, highway thin} (vermilion): parallel bimodal architectures ($R_{\rm JKS} > R_H$) let electric current ride through the charged fine matrix while fluid bypasses rapidly through wide neutral highways. This regime arises in hierarchical porous electrodes, such as flow-through capacitive deionization and redox-flow battery scaffolds, engineered to pair high charge storage with low pumping resistance.
\item \textit{R3: throat overlapped, cavity thin} (plum): series constrictions ($R_{\rm JKS} < R_H$) dilute surface charge inside wide neutral cavities while narrow charged necks choke flow and generate opposing internal electric dipoles. This behavior is common in tight shales, clay-bearing sedimentary rocks, and constricted fibrillar barriers such as plant xylem pit membranes.
\item \textit{R4: thin EDL, surface-conduction dominated} ($\mathrm{Du} \ge 1$, emerald): double layers hug the pore walls geometrically, yet intense wall conduction still exceeds bulk conduction and distorts three-dimensional electric fields. This regime occurs in freshwater-saturated tight sandstones, colloidal packings, and dilute catalyst layers.
\item \textit{R5: thin EDL, bulk-dominated} ($\mathrm{Du} < 1$, slate): neutral pore interiors carry both fluid and electric current, recovering classical thin-EDL electroosmosis and bulk conduction. This limit describes open sandstones, coarse granular aquifers, and high-salinity porous electrodes.
\end{enumerate}

All 853 converged three-dimensional simulations map cleanly onto this five-regime framework (Fig.~\ref{fig:1}a--b). Pore geometry and electrolyte salinity set $R_H/\lambda_{\rm D}$ and $R_{\rm JKS}/R_H$ in Fig.~\ref{fig:1}a, placing a material into R1, R2, R3, or the thin-EDL quadrant. Once double layers are thin, wall electrostatics (such as surface potential, fixed surface charge, or Stern-layer capacitance) controls how strongly counterions accumulate near the walls. Stronger wall charging raises $\mathrm{Du}$ and moves a material upward across the $\mathrm{Du} = 1$ line in Fig.~\ref{fig:1}b, expanding the range of pore sizes and salinities that operate in R4 rather than R5, whereas weaker wall potential or Stern capacitance lowers $\mathrm{Du}$ and contracts R4 (full maps across six wall and diffusivity conditions appear in SI Fig.~S3).

Real laboratory measurements highlight behavior that classical models cannot capture (Fig.~\ref{fig:1}c--e). First, we compared our closure against streaming-potential measurements across 14 natural sandstone cores saturated with aqueous NaCl by Walker \& Glover\cite{walker2018} (Fig.~\ref{fig:1}c--d). In these experiments, a pressure drop is applied across each water-saturated rock core at zero net electric current, and the resulting streaming-potential coupling coefficient ($|C_{\rm sp}| = |\Delta \Phi / \Delta p| = |L_{02}^*/L_{22}^*|$) is measured as salt concentration $c_f$ varies over three orders of magnitude alongside electrical conductivity and permeability. In an open, coarse-pored sandstone (core F1D, Fig.~\ref{fig:1}c), bulk pore water carries almost all electrical current at every salinity ($\mathrm{Du} < 1$, regime R5), so $|C_{\rm sp}|$ rises steadily as salinity drops and the water becomes more resistive. In a tight, fine-pored sandstone (core F3Q), the rock follows the same rise at high salinity (R5), but at lower salinity its charged walls begin to conduct more current than the dilute pore water ($\mathrm{Du} \ge 1$, crossing into R4). This conductive wall layer provides an electrical return path that shorts out the streaming current, causing $|C_{\rm sp}|$ to bend over and flatten into a low-salinity plateau.

Classical Helmholtz--Smoluchowski (HS) theory assumes thin double layers with bulk-only conduction (strictly R5), under which pore geometry cancels out of $C_{\rm sp} = \epsilon_{\rm f}\zeta^*/(\eta \sigma_{\rm b})$ (where $\sigma_{\rm b}$ is the bulk electrolyte conductivity). Consequently, classical HS predicts a single geometry-independent dashed line for both rocks in Fig.~\ref{fig:1}c, continuing straight upward at low salinity and missing the R4 rollover in tight cores. Because our closure retains surface conduction and pore geometry inside both $L_{02}^*$ and $L_{22}^*$, it naturally separates open and tight rocks onto distinct curves. When wall potential is estimated from measured rock pH using silica charge regulation,\cite{behrens2001} the closure already captures the low-salinity rollover across R4 and R5, and allowing a salinity-dependent wall potential alongside fitted Stern surface conductance brings all 14 cores onto a single parity line (Fig.~\ref{fig:1}c--d and SI Table~S10). Because independent wall-area measurements are unavailable for these micron-scale rocks, we set $R_H = R_{\rm JKS}$ (in thin double layers, any constant ratio between the two radii is absorbed into the fitted surface conductance); these rock datasets, along with companion sandstone and ceramic benchmarks,\cite{thanh2018} therefore test the R4--R5 surface-conduction crossover rather than two-lengthscale separation (SI Section~S7).

Second, we compared our closure against membrane diffusion-potential measurements by Gelde et al.\cite{gelde2021} on a $\mathrm{TiO}_2$-coated nanoporous alumina membrane with $13\,\mathrm{nm}$ pores (Fig.~\ref{fig:1}e). Here, the membrane separates a fixed reference NaCl reservoir from a second reservoir whose concentration $C_v$ is swept over two decades, and the open-circuit membrane voltage $\Delta \Phi_{\rm mbr}$ is recorded. At low salinity, double layers overlap across the $13\,\mathrm{nm}$ pores (R1), excluding co-ions so the voltage follows the steep ideal Donnan limit (dashed line). As salinity rises into R4 and R5, double layers thin inside the pores and both ions pass through the neutral interior, weakening selectivity and bending the measured voltage away from the Donnan line toward the bulk diffusion limit. Neither ideal Donnan theory nor bulk Nernst--Planck theory can bridge this transition, whereas our closure tracks the entire curve using a single fitted surface charge density ($\sigma_{\rm s}^* = +32.5\,\mathrm{mC\,m^{-2}}$), also improving upon a matched one-parameter uniform-charge Teorell--Meyer--Sievers model (SI Table~S10). Taken together, Fig.~\ref{fig:1}c--e show that our framework is consistent with laboratory data and captures the physical trends across R1, R4, and R5, though important experimental gaps remain: these benchmarks rely on fitted surface chemistry or surface conductance, and direct tests combining independent three-dimensional pore characterization $(R_H, K_0, F)$ with multi-salinity coupled measurements in heterogeneous nanoporous media ($R_H \neq R_{\rm JKS}$) are still needed.

\section*{Pore-scale physics and transport closures}

\begin{figure}[p]
\centering
\includegraphics[width=\textwidth,height=0.74\textheight,keepaspectratio]{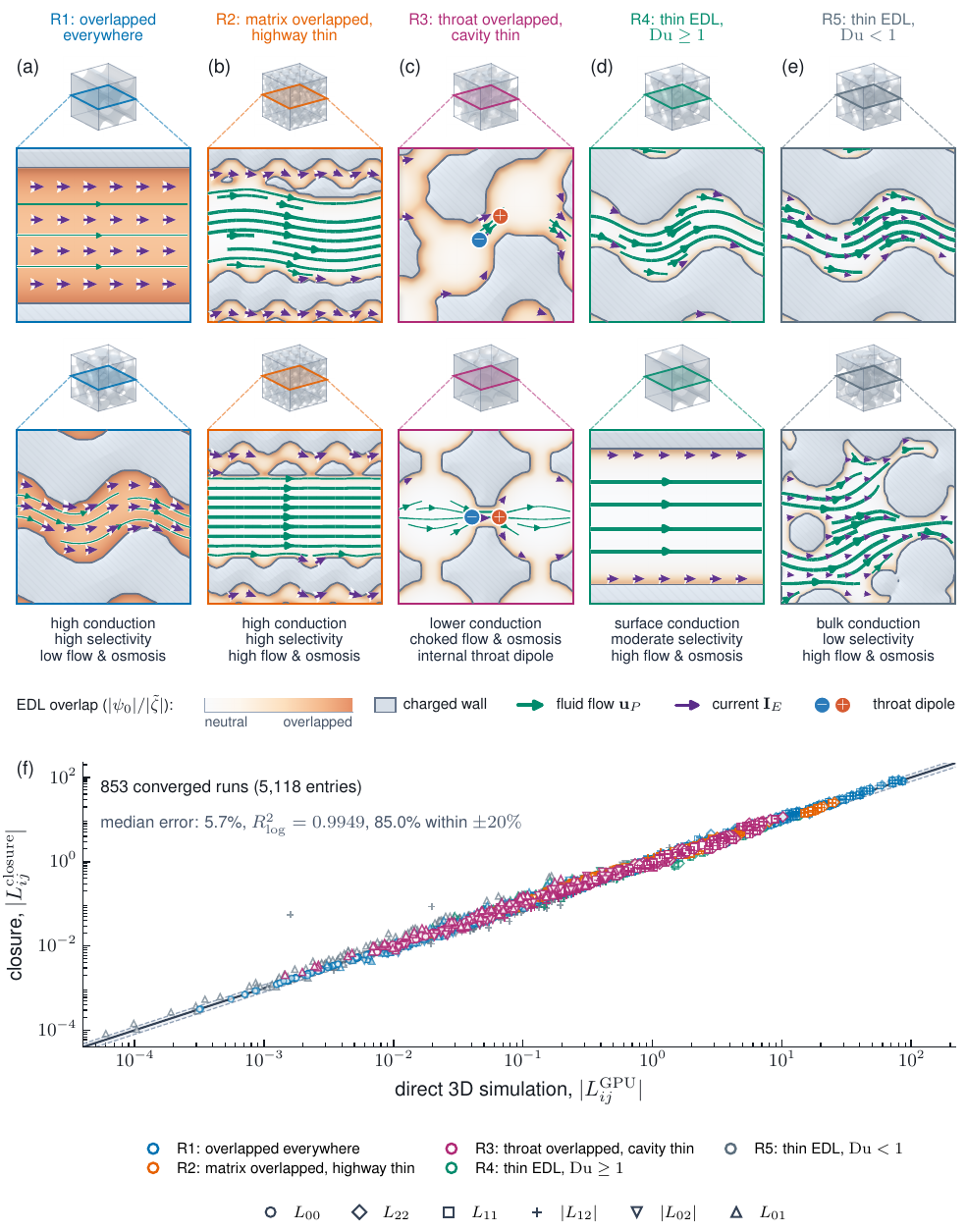}
\caption{\textbf{Pore-scale transport across five regimes and parity validation.} (a--e)~Direct three-dimensional simulations showing two distinct microstructures in each regime (top and bottom rows), with three-dimensional thumbnails locating each two-dimensional cross-section. Shading shows equilibrium double-layer overlap, emerald streamlines show pressure-driven flow ($\mathbf{u}_P$), violet arrows show applied-field electric current ($\mathbf{I}_E$), and ($-$/$+$) markers in (c) indicate pressure-induced internal electric dipoles. Top/bottom pairs are: (a)~R1 uniform nanopores and open gyroid; (b)~R2 bimodal highway--sponge and highway--gyroid; (c)~R3 cavity--throat bed and periodic cavity array; (d)~R4 open gyroid and uniform nanopores; and (e)~R5 open gyroid and random sphere packing (exact operating parameters in SI). (f)~Parity comparison of all six independent Onsager coefficients predicted by Eq.~\eqref{eq:closure_dim_main} against all 853 converged three-dimensional simulations (5,118 entries across six orders of magnitude), colored by regime R1--R5 and marked by matrix entry.}
\label{fig:2}
\end{figure}

The physical separation between $R_H$ and $R_{\rm JKS}$ directly determines how the six entries of $\mathbf{L}^*$ depend on pore geometry and salinity. Because $R_H$ weights fine, high-surface-area pores where fluid flow is weak, the ratio $R_H/\lambda_{\rm D}$ measures how strongly counterions accumulate near solid walls relative to the neutral pore volume. It therefore governs the diffusive and conductive ion-transport coefficients: salt diffusivity ($L_{11}^*$), migration--diffusion coupling and ion selectivity ($L_{12}^*$), and electrical conductivity ($L_{22}^*$). Conversely, because $R_{\rm JKS}$ weights the widest connected pathways that carry fluid under a pressure gradient, the ratio $R_{\rm JKS}/\lambda_{\rm D}$ governs the fluid-coupled transport coefficients: diffusioosmosis ($L_{01}^*$), electroosmosis and streaming current ($L_{02}^*$), and the electroviscous drag reducing hydraulic permeability ($L_{00}^*$). Formal asymptotic analysis of the thin- and thick-double-layer limits confirms this exact split (SI Section~S4).

Direct three-dimensional simulations across ten microstructures (two distinct geometries in each regime) illustrate how this decoupling plays out inside real pore networks (Fig.~\ref{fig:2}a--e). Within each column, structurally different geometries exhibit the same qualitative transport behavior. In R1 (uniform nanopores and an open gyroid, Fig.~\ref{fig:2}a), overlapping double layers fill every pore with counterions and exclude co-ions, producing strong electric current and high selectivity alongside heavy viscous resistance. In R5 (an open gyroid and a random sphere packing, Fig.~\ref{fig:2}e), wide neutral interiors carry both rapid fluid flow and uniform bulk current, resulting in low selectivity. Comparing the same open gyroid across R4 (Fig.~\ref{fig:2}d) and R5 (Fig.~\ref{fig:2}e) highlights the effect of surface conduction: both states pass rapid flow through neutral pore cores, yet electric current hugs the thin charged walls in R4 and fills the neutral interior in R5. Heterogeneous networks break single-scale trade-offs in opposite ways. In R2 (a bimodal highway--sponge and a highway--gyroid, Fig.~\ref{fig:2}b), current rides through the overlapped fine matrix while fluid bypasses rapidly through wide neutral highways, pairing strong conduction and selectivity with fast flow. Conversely, in R3 (a disordered cavity--throat bed and a periodic cavity array, Fig.~\ref{fig:2}c), wide neutral cavities dilute average surface conduction while narrow charged throats choke flow and sweep counterions into opposing internal electric dipoles ($-$/$+$), imposing extra electroviscous drag even at zero applied voltage.

Guided by this physical separation, we construct the complete $3 \times 3$ dimensional Onsager matrix $\mathbf{L}^*$ from two fast ($<0.5\,\mathrm{ms}$) one-dimensional cylindrical reference pores (one of radius $R_H$ for ion diffusion and conduction, and one of radius $R_{\rm JKS}$ for fluid-coupled transport), scaled by the uncharged formation factor $F$ and Darcy permeability $K_0$:
\begin{equation}
\begin{gathered}
\mathbf{L}^* =
\begin{pmatrix}
L_{00}^* & \mathbf{m}^{*T} \\
\mathbf{m}^* & \mathbf{L}_{\rm ion}^*
\end{pmatrix},
\qquad
\mathbf{m}^* = \frac{f_{\rm eo}}{F}\,\mathbf{m}^{\rm conv}(R_{\rm JKS}),
\qquad
\mathbf{L}_{\rm ion}^* = \frac{1}{F}\,\mathbf{L}_{\rm ion}^{\rm diff}(R_H) + \frac{f_{\rm eo}}{F}\,\mathbf{L}_{\rm ion}^{\rm conv}(R_{\rm JKS}), \\[4pt]
L_{00}^* = S^* + \frac{K_0/\eta - S^*}{1 + c_{\rm sc}\,\chi_{\rm drag}\,Z_{\rm JKS}},
\qquad
S^* = \mathbf{m}^{*T}(\mathbf{L}_{\rm ion}^*)^{-1}\mathbf{m}^*.
\end{gathered}
\label{eq:closure_dim_main}
\end{equation}
Here, $\mathbf{L}_{\rm ion}^{\rm diff}(R_H)$ is the $2 \times 2$ diffusive--migrative ionic block of the $R_H$ reference cylinder (evaluated with stationary fluid), while $\mathbf{m}^{\rm conv}(R_{\rm JKS})$ and $\mathbf{L}_{\rm ion}^{\rm conv}(R_{\rm JKS})$ are the two-component osmotic--electrokinetic coupling vector and convective ionic block of the $R_{\rm JKS}$ reference cylinder. Evaluating full one-dimensional reference pores automatically captures nonlinear wall potentials, fixed surface charge, Stern capacitance, and unequal ion diffusivities. Two dimensionless geometric factors encode three-dimensional pore structure from the uncharged scalars $(\tau_a, R_{\rm JKS}/R_H)$ alone: an electroosmotic attenuation factor $f_{\rm eo} \le 1$ and a constriction-drag factor $\chi_{\rm drag}$ multiplying the electrokinetic drag index $Z_{\rm JKS}$ of the $R_{\rm JKS}$ pore (explicit definitions and curved-boundary thin-EDL calibration appear in SI Section~S5). With the functional form guided by physical limits and diagnostic checks, curved-wall thin-EDL simulations set the surface-conduction crossover gate, and calibration on the baseline library fixes two empirical constants ($c_{\rm eo} = 0.8445$ and $c_{\rm sc} = 0.1811$; full parameter provenance in SI Section~S5). By construction, Eq.~\eqref{eq:closure_dim_main} recovers uncharged Darcy--Fick--Ohm transport at zero wall charge, recovers the classical thin-EDL Overbeek--Morrison limit ($f_{\rm eo} \to 1$) in bulk-dominated R5, and guarantees symmetry and strict thermodynamic positive definiteness ($L_{00}^* > S^*$) unconditionally via the Schur complement $S^*$.

Two straight cylindrical pores scaled by $1/F$ cannot capture three-dimensional transport on their own. On a straight tube, electric fields stay parallel to uniform walls, giving $f_{\rm eo} = 1$ and $K_{\rm sc} = K_0$. Once pores bend and constrict, insulating walls in R5 ($\mathrm{Du} \ll 1$) focus electric fields into narrow throats, pumping fluid cleanly through bottlenecks without pressure buildup ($f_{\rm eo} = 1$). When wall conduction is strong (R4) or double layers overlap (R1--R3), however, charged walls act as conductive skins whose conductance scales with perimeter ($\propto R$) rather than area ($\propto R^2$). They divert electric field from narrow necks into wide cavities; the cavities then pump more fluid than the necks can accept, creating internal back-pressure, core recirculation, and electroosmotic attenuation ($f_{\rm eo} < 1$). Under pressure flow, narrow charged necks similarly build opposing charge dipoles (Fig.~\ref{fig:2}c) that reduce permeability ($K_{\rm sc} < K_0$).

Real three-dimensional networks also introduce four geometric effects absent in two dimensions. First, only in three dimensions can both solid and fluid phases percolate continuously at realistic porosities, enabling continuous wall-sheet conduction across touching grains even when bulk throats pinch. Second, out-of-plane bypass around obstacles supports connected highway--matrix networks and lowers tortuosity. Third, circular three-dimensional necks scale more sharply with radius ($R^4/R^2/R^1$ for flow, bulk current, and wall current) than planar slots ($h^3/h^1/h^0$), amplifying $R_{\rm JKS}/R_H$ contrast, recirculation, and throat drag. Fourth, doubly curved walls, grain contacts, and transverse roughness increase wall area (shrinking $R_H$) without contributing proportionately to axial surface current.

Figure~\ref{fig:2}f tests Eq.~\eqref{eq:closure_dim_main} across all 853 converged three-dimensional simulations spanning 48 architectures, all five regimes, three wall models, and asymmetric diffusivities. Across six orders of magnitude, predicted and simulated values agree closely with no sign errors or thermodynamic violations, though errors on electroosmosis and conductivity are larger in strongly heterogeneous pores and unseen wall conditions, comparable to the numerical error of approximating curved pores on a $64^3$ voxel grid (SI Tables~S2--S5 and~S11). Comparing against simpler models with the same number of fitted constants shows what each piece does: $f_{\rm eo}$ corrects three-dimensional electroosmosis, using both $R_H$ and $R_{\rm JKS}$ improves conductivity in heterogeneous pores, and basing the flow-coupled terms on $R_{\rm JKS}$ in Eq.~\eqref{eq:closure_dim_main} prevents unphysical negative-permeability or thermodynamic violations (SI Table~S5). Blind tests on four real X-ray scans show both where this description helps and where it falls short: the two-radius model clearly beats a single-radius model on Berea sandstone, which has two distinct pore scales, whereas $R_{\rm JKS}$ alone gives lower conductivity error on the other three scans (Ketton limestone, a battery cathode, and a tightly pinched glass beadpack), where rough wall features add geometric area without carrying axial current and touching grains let wall current bypass narrow throats (SI Table~S12). Testing an electric-field-weighted pore length (which downweights electrically inactive crevices using an uncharged Laplace field) across our held-out three-dimensional library confirms this physical trade-off directly (SI Section~S5). Field weighting sharpens conductivity predictions in rough, constricted, and disordered pores where side pockets carry little current, but underpredicts bimodal highway--matrix networks where wall charging activates the high-area fine matrix. Substituting this tangential field-weighted length directly onto the four raw X-ray scans with no refitting reduces conductivity error below $8\%$ on every scan and lowers overall error below $7\%$ (and below $5\%$ when also used in the constriction factor; SI Table~S12). Geometric $R_H$ thus remains the practical default when only bulk measurements are available or when bimodal highway--matrix pores dominate, whereas field weighting provides a direct image-based refinement for rough or tightly pinched three-dimensional scans.

\section*{Applications in electrochemistry, geophysics, and biology}

\begin{figure}[tp]
\centering
\includegraphics[width=\textwidth]{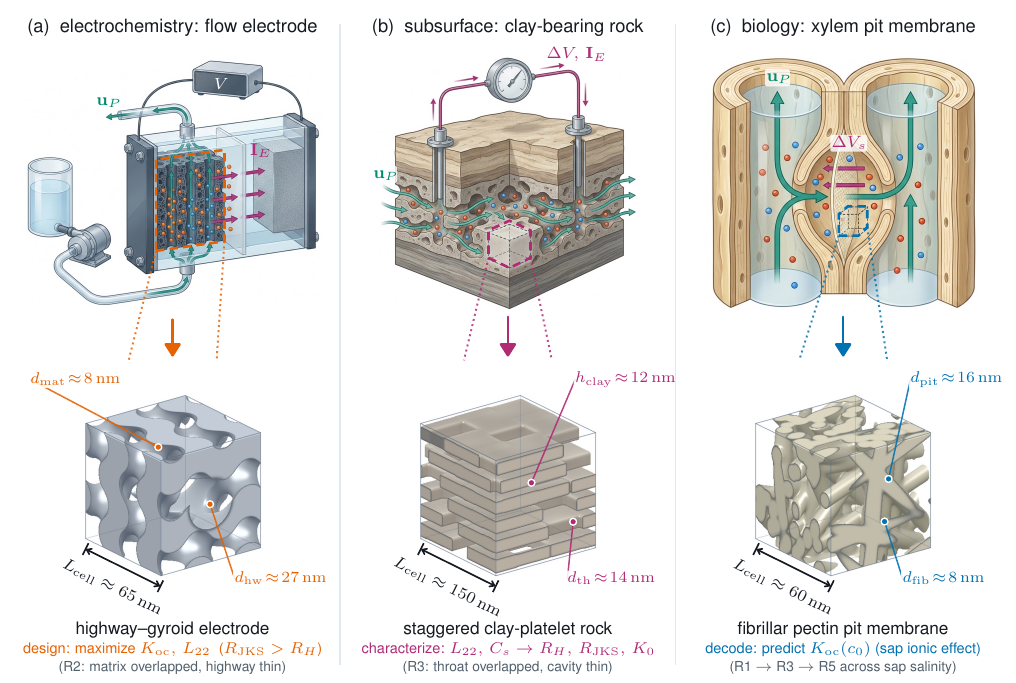}
\caption{\textbf{Cross-domain applications of the two-lengthscale transport closure.} Top row: cutaway schematics locating the charged porous medium (dashed box) within each system, with fluid flow in emerald, counterions in vermilion, co-ions in blue, and electrical signals in plum. Bottom row: corresponding three-dimensional unit cells mapped to aqueous 1:1 electrolytes at room temperature. (a)~Electrochemistry: inverse design of a flow-through capacitive porous electrode selects a bicontinuous highway--gyroid architecture near the R2 boundary, pairing wide flow highways with fine nanoporous matrix channels. (b)~Subsurface geophysics: multi-salinity inversion of electrical conductivity and streaming-potential coupling separates clay interlayer spacing from narrow flow throats in R3 to infer hidden hydraulic permeability. (c)~Plant biology: salinity sweeps across a constricted three-dimensional cellulose--pectin xylem pit membrane cross from R1 through R3 into R5, quantifying how rigid-wall electrokinetics depends on three-dimensional pit geometry and local salt concentration polarization.}
\label{fig:3}
\end{figure}

In practice, Eq.~\eqref{eq:closure_dim_main} turns the four standard uncharged measurements introduced above into sub-millisecond predictions of coupled fluid, ionic, and electrical transport across arbitrary salinity and wall chemistry. Capturing all of these effects together is essential: maximizing conductivity alone pushes pores into R1 and chokes flow, maximizing permeability alone pushes pores into R5 and eliminates selectivity, and neglecting three-dimensional attenuation or throat drag causes large errors in permeability inversion and biological conductance estimates. Figure~\ref{fig:3} illustrates three distinct capabilities enabled by this framework in aqueous electrolytes at room temperature: inverse design, non-invasive characterization, and mechanistic hypothesis testing.

First, in electrochemistry, nanoporous flow-through electrodes for brackish capacitive deionization and thin-film coatings require both high ionic conductivity and low pumping resistance (high open-circuit permeability at zero net electric current; Fig.~\ref{fig:3}a).\cite{suss2012,fornercuenca2019} At brackish salinity ($10\,\mathrm{mM}$, where the Debye length is $\sim 3\,\mathrm{nm}$), we used Eq.~\eqref{eq:closure_dim_main} to screen 37 parametric three-dimensional architectures in under $40\,\mathrm{s}$ on a desktop computer. The search identifies a bicontinuous highway--gyroid architecture near the R2 boundary, illustrated in Fig.~\ref{fig:3}a with $\sim 27\,\mathrm{nm}$ open highways and $\sim 8\,\mathrm{nm}$ gyroid matrix pores. Follow-up three-dimensional GPU simulations across six highway radii confirm exact Pareto ranking and show that widening the highway further toward the thin-strut limit boosts permeability more than twofold at nearly unchanged conductivity (SI Table~S7 and Fig.~S5d; companion harvester and membrane designs appear in SI Table~S6). Comparing absolute permeabilities also highlights a practical trade-off: aligned straight cylinders (parallel wide and fine tubes) outperform gyroids on pure axial transport because their tortuosity is unity, whereas bicontinuous gyroids offer transverse ion connectivity, mechanical self-support, and resilience against single-channel blockage or fouling.

Second, in subsurface geophysics, natural formations cannot be architected; instead, the goal is to infer hidden hydraulic permeability and pore sizes non-invasively from borehole logs of electrical conductivity and streaming-potential coupling across salinity (Fig.~\ref{fig:3}b).\cite{pride1994,revil1997} Because low-frequency streaming potentials remain sensitive to pore throat size only before saturating in the thin-double-layer plateau, this inversion targets tight shales and clay-bearing rocks in R3. In that regime, conductivity tracks high-area clay interlayers ($R_H$) while streaming signals track narrow flow throats ($R_{\rm JKS}$). Inverting electrical logs generated by independent three-dimensional GPU simulations on synthetic staggered clay platelets recovers both pore length scales within $10\%$ and absolute hydraulic permeability within $15\%$, remaining well-conditioned under measurement noise, formation-factor uncertainty, and silica charge regulation in synthetic stress tests (SI Table~S8). On two additional digital rocks, however, inferred permeability errors are substantially larger because moderate closure errors amplify through $K_0 \propto R_{\rm JKS}^2$ when salinity windows are narrow or pore-size contrast is weak (SI Table~S8), underscoring that reliable field inversion requires broad multi-salinity coverage across the R3 crossover and accurate wall chemistry.

Third, in plant biology, rising xylem sap salinity lowers hydraulic resistance across angiosperm bordered pit membranes, a phenomenon known as the ``ionic effect'' (Fig.~\ref{fig:3}c).\cite{zwieniecki2001,santiago2013} A longstanding question is how much of this conductance gain comes from rigid-wall electrokinetics versus pectin hydrogel deswelling. Modeling ionized pectin walls via fixed surface charge in aqueous KCl across a constricted three-dimensional cellulose--pectin fibrillar mesh sweeps transport from R1 through R3 into R5 as sap concentration increases from $1$ to $50\,\mathrm{mM}$. When bulk salt concentration stays uniform across the pit membrane (zero electric current), both Eq.~\eqref{eq:closure_dim_main} and direct three-dimensional simulations predict only a modest conductance gain of roughly $7\%$, whereas classical one-dimensional capillary models\cite{santiago2013} substantially overestimate low-salinity drag because they ignore three-dimensional attenuation (SI Table~S9 and Fig.~S5c). If salt transport is instead constrained to zero excess ion flux across the membrane (a conditional check for strong concentration buildup, which differs from zero total salt flux and shows a wider gap between closure and direct simulation; SI Table~S9), the same rigid pores can produce conductance gains comparable to the $10$--$30\%$ increases observed in plants. Separating rigid-wall electrokinetics from hydrogel deswelling therefore requires knowing both the three-dimensional pit structure and whether local salt buildup occurs across the membrane.

Across all three examples, the central takeaway is practical: the two-lengthscale model and closures provide a fast way to rank competing pore architectures, identify which physical couplings matter most, and narrow candidate mechanisms. Turning these predictions into quantitative designs, field permeability estimates, or definitive biological conclusions, however, still requires careful experimental measurements that independently characterize pore structure, wall chemistry, and operating boundary conditions.

\section*{Multi-ion electrolytes}

Practical electrochemical separations, lithium extraction brines, batteries, and biological fluids rarely contain a single binary salt; instead, they involve three or more ionic species with distinct valences and diffusivities. Because the separation between wall ion storage ($R_H$) and connected flow pathways ($R_{\rm JKS}$) is purely geometric, Eq.~\eqref{eq:closure_dim_main} generalizes directly without refitting to arbitrary $N$-ion mixtures described by an $(N+1) \times (N+1)$ Onsager matrix. One simply evaluates the diffusive--migrative block at $R_H$ and the convective--osmotic terms at $R_{\rm JKS}$ from the $N$-ion one-dimensional cylindrical equations, keeping all three-dimensional geometric factors and the thermodynamic Schur bound unchanged (explicit equations in SI Section~S5).

We tested this generalization zero-shot against 24 unseen three-dimensional GPU simulations of a ternary $\mathrm{Li}^+/\mathrm{Mg}^{2+}/\mathrm{Cl}^-$ mixture across canonical and constricted pore architectures (SI Table~S4). Without adjusting any constant, the closure reproduces individual species conductances and electroosmosis within $8$--$10\%$ median error and predicts $\mathrm{Mg}^{2+}/\mathrm{Li}^+$ selectivity within $5\%$. Although this dilute mean-field benchmark omits finite ion size and electrostatic correlations, which matter for divalent ions such as $\mathrm{Mg}^{2+}$ at high wall potentials, it confirms that the geometric two-lengthscale mapping extends naturally beyond binary salts.

\section*{Limitations and outlook}

Our continuum equations rely on idealized assumptions that break down under extreme confinement or high concentration. Specifically, dilute rigid-wall Poisson--Nernst--Planck and no-slip Stokes theory omits steric crowding,\cite{kilic2007} electrostatic correlations and overscreening in concentrated or multivalent salts,\cite{bazant2011,gupta2020prl2} and dielectric decrement or ion dehydration in sub-nanometer pores.\cite{chmiola2006,kavokine2021,sudhakar2025} It also excludes hydrodynamic wall slip, poroelastic matrix deformation,\cite{moyne2006,frank1987,zwieniecki2001} Faradaic reactions, and strong concentration polarization. At the closure level, compressing three-dimensional geometry into four uncharged scalars loses exact accuracy under extreme pore-size contrast, severe throat pinching (where continuous grain-surface conduction bypasses bulk pathways), rough transverse wall area on real tomograms, and very broad pore-size dispersion (SI Section~S2). Experimentally, while sandstone and nanoporous-alumina benchmarks validate transitions across R1, R4, and R5, simultaneous laboratory measurements of independent three-dimensional pore structure and multi-salinity coupled transport in heterogeneous nanoporous media remain the decisive next test.

Nevertheless, the central physical principle established here extends beyond the ideal dilute limit. Whenever interfacial ion storage tracks wall surface area while viscous flow tracks connected pathways, ion inventory and fluid-coupled transport separate onto $R_H$ and $R_{\rm JKS}$, and surface-conduction dominance ($\mathrm{Du}$) governs the transition between wall-distorted and bulk-like three-dimensional electrokinetics. Because Eq.~\eqref{eq:closure_dim_main} treats the two one-dimensional reference pores as modular inputs, richer microscale physics can be added directly in one dimension without repeating three-dimensional simulation campaigns. These extensions include modified Poisson--Boltzmann thermodynamics, concentrated Stefan--Maxwell friction, wall slip, charge regulation, poroelastic mechanics, anisotropic transport tensors, and frequency-domain impedance.\cite{henrique2025,mirzadeh2014} Combining explicit physical modeling with large-scale three-dimensional continuum computation thus establishes a fast, thermodynamically consistent bridge between nanoscale electrokinetics and macroscopic porous-media transport across electrochemistry, geophysics, and biology.

\section*{Use of AI tools}

Artificial intelligence (AI) tools were used throughout this study under continuous human direction, extending recent human-guided AI workflows in soft matter and transport modeling.\cite{ganguly2026shape,gupta2026ai} Rather than treating AI as an autonomous researcher, the authors defined the physical problem, governing continuum equations, boundary conditions, validation criteria, and scientific interpretations at every stage, while using AI assistants to accelerate implementation and verification. Specifically, AI-assisted coding supported GPU solver engineering, automated test harnesses, and large-scale data post-processing, experimental benchmark scripting, and figure generation. On the theoretical side, AI tools assisted with symbolic perturbation algebra, Buckingham $\Pi$ dimensional reductions, parameter sensitivity checks, and iterative editing of the manuscript and Supplementary Information for clarity.

Gemini (Gemini Neon) served as the primary model across modeling, numerical post-processing, analytical checks, and manuscript preparation. To guard against single-model blind spots and confirmation bias, independent frontier models from other developers (including GPT and Claude) were used in separate, context-isolated sessions to cross-validate derivations, check mathematical bounds, audit consistency between the main text and Supplementary Information, and stress-test physical claims as mock peer referees. All numerical outputs were verified independently against analytical single-pore limits, an independent CPU finite-volume solver, smooth body-fitted DOLFINx benchmarks, and exact Onsager reciprocity and positive-definiteness checks. The authors reviewed, verified, and take full responsibility for all code, calculations, interpretations, and final text.

\section*{Acknowledgments}

A.G. thanks the NSF CAREER program (CBET-2238412) and the Air Force Office of Scientific Research (Grant No. FA9550-25-1-0176, Young Investigator Program Award) for financial support.

\bibliographystyle{unsrtnat}
\bibliography{references}

\begin{thebibliography}{72}
\providecommand{\natexlab}[1]{#1}
\providecommand{\url}[1]{\texttt{#1}}
\expandafter\ifx\csname urlstyle\endcsname\relax
  \providecommand{\doi}[1]{doi: #1}\else
  \providecommand{\doi}{doi: \begingroup \urlstyle{rm}\Url}\fi

\bibitem[Forner-Cuenca and Brushett(2019)]{fornercuenca2019}
A.~Forner-Cuenca and F.~R. Brushett.
\newblock Engineering porous electrodes for next-generation redox flow
  batteries: recent progress and opportunities.
\newblock \emph{Curr. Opin. Electrochem.}, 18:\penalty0 113--122, 2019.

\bibitem[Simon and Gogotsi(2020)]{simon2020}
P.~Simon and Y.~Gogotsi.
\newblock Perspectives for electrochemical capacitors and related devices.
\newblock \emph{Nat. Mater.}, 19:\penalty0 1151--1163, 2020.

\bibitem[Suss et~al.(2012)Suss, Baumann, Bourcier, Spadaccini, Rose, Santiago,
  and Stadermann]{suss2012}
M.~E. Suss, T.~F. Baumann, W.~L. Bourcier, C.~M. Spadaccini, K.~A. Rose, J.~G.
  Santiago, and M.~Stadermann.
\newblock Capacitive desalination with flow-through electrodes.
\newblock \emph{Energy Environ. Sci.}, 5:\penalty0 9511--9519, 2012.

\bibitem[Porada et~al.(2013)Porada, Zhao, van~der Wal, Presser, and
  Biesheuvel]{porada2013}
S.~Porada, R.~Zhao, A.~van~der Wal, V.~Presser, and P.~M. Biesheuvel.
\newblock Review on the science and technology of water desalination by
  capacitive deionization.
\newblock \emph{Prog. Mater. Sci.}, 58:\penalty0 1388--1442, 2013.

\bibitem[Post et~al.(2007)Post, Veerman, Hamelers, Euverink, Metz, Nymeijer,
  and Buisman]{post2007}
J.~W. Post, J.~Veerman, H.~V.~M. Hamelers, G.~J.~W. Euverink, S.~J. Metz,
  K.~Nymeijer, and C.~J.~N. Buisman.
\newblock Salinity-gradient power: Evaluation of pressure-retarded osmosis and
  reverse electrodialysis.
\newblock \emph{J. Membr. Sci.}, 288:\penalty0 218--230, 2007.

\bibitem[Logan and Elimelech(2012)]{logan2012}
B.~E. Logan and M.~Elimelech.
\newblock Membrane-based processes for sustainable power generation using
  water.
\newblock \emph{Nature}, 488:\penalty0 313--319, 2012.

\bibitem[Siria et~al.(2013)Siria, Poncharal, Biance, Fulcrand, Blase, Purcell,
  and Bocquet]{siria2013}
A.~Siria, P.~Poncharal, A.-L. Biance, R.~Fulcrand, X.~Blase, S.~T. Purcell, and
  L.~Bocquet.
\newblock Giant osmotic energy conversion measured in a single transmembrane
  boron nitride nanotube.
\newblock \emph{Nature}, 494:\penalty0 455--458, 2013.

\bibitem[Kamcev and Freeman(2016)]{kamcev2016}
J.~Kamcev and B.~D. Freeman.
\newblock Charged polymer membranes for environmental/energy applications.
\newblock \emph{Annu. Rev. Chem. Biomol. Eng.}, 7:\penalty0 111--133, 2016.

\bibitem[van~der Heyden et~al.(2007)van~der Heyden, Bonthuis, Stein, Meyer, and
  Dekker]{vanderheyden2007}
F.~H.~J. van~der Heyden, D.~J. Bonthuis, D.~Stein, C.~Meyer, and C.~Dekker.
\newblock Power generation by pressure-driven transport of ions in nanofluidic
  channels.
\newblock \emph{Nano Lett.}, 7:\penalty0 1022--1025, 2007.

\bibitem[Bocquet and Charlaix(2010)]{bocquet2010}
L.~Bocquet and E.~Charlaix.
\newblock Nanofluidics, from bulk to interfaces.
\newblock \emph{Chem. Soc. Rev.}, 39:\penalty0 1073--1095, 2010.

\bibitem[Pride(1994)]{pride1994}
S.~Pride.
\newblock Governing equations for the coupled electromagnetics and acoustics of
  porous media.
\newblock \emph{Phys. Rev. B}, 50:\penalty0 15678--15696, 1994.

\bibitem[Revil and Glover(1997)]{revil1997}
A.~Revil and P.~W.~J. Glover.
\newblock Theory of ionic-surface electrical conduction in porous media.
\newblock \emph{Phys. Rev. B}, 55:\penalty0 1757--1773, 1997.

\bibitem[Frank and Grodzinsky(1987)]{frank1987}
E.~H. Frank and A.~J. Grodzinsky.
\newblock Cartilage electromechanics--{I}. {E}lectrokinetic transduction and
  the effects of electrolyte p{H} and ionic strength.
\newblock \emph{J. Biomech.}, 20:\penalty0 615--627, 1987.

\bibitem[Weinbaum et~al.(1994)Weinbaum, Cowin, and Zeng]{weinbaum1994}
S.~Weinbaum, S.~C. Cowin, and Y.~Zeng.
\newblock A model for the excitation of osteocytes by mechanical
  loading-induced bone fluid shear stresses.
\newblock \emph{J. Biomech.}, 27:\penalty0 339--360, 1994.

\bibitem[Deen et~al.(2001)Deen, Lazzara, and Myers]{deen2001}
W.~M. Deen, M.~J. Lazzara, and B.~D. Myers.
\newblock Structural determinants of glomerular permeability.
\newblock \emph{Am. J. Physiol. Renal Physiol.}, 281:\penalty0 F579--F596,
  2001.

\bibitem[Zwieniecki et~al.(2001)Zwieniecki, Melcher, and
  Holbrook]{zwieniecki2001}
M.~A. Zwieniecki, P.~J. Melcher, and N.~M. Holbrook.
\newblock Hydrogel control of xylem hydraulic resistance in plants.
\newblock \emph{Science}, 291:\penalty0 1059--1062, 2001.

\bibitem[Newman and Thomas-Alyea(2004)]{newman2004}
J.~Newman and K.~E. Thomas-Alyea.
\newblock \emph{Electrochemical Systems}.
\newblock Wiley, Hoboken, 3rd edition, 2004.

\bibitem[Kitto and Kamcev(2024)]{kitto2024}
D.~Kitto and J.~Kamcev.
\newblock Predicting the conductivity-selectivity trade-off and upper bound in
  ion-exchange membranes.
\newblock \emph{ACS Energy Lett.}, 9:\penalty0 1346--1352, 2024.

\bibitem[Darcy(1856)]{darcy1856}
H.~Darcy.
\newblock \emph{Les fontaines publiques de la ville de Dijon}.
\newblock Dalmont, Paris, 1856.

\bibitem[Kozeny(1927)]{kozeny1927}
J.~Kozeny.
\newblock \"{U}ber kapillare {L}eitung des {W}assers im {B}oden.
\newblock \emph{Sitzungsber. Akad. Wiss. Wien}, 136:\penalty0 271--306, 1927.

\bibitem[Carman(1937)]{carman1937}
P.~C. Carman.
\newblock Fluid flow through granular beds.
\newblock \emph{Trans. Inst. Chem. Eng.}, 15:\penalty0 150--166, 1937.

\bibitem[Bruggeman(1935)]{bruggeman1935}
D.~A.~G. Bruggeman.
\newblock Berechnung verschiedener physikalischer {K}onstanten von heterogenen
  {S}ubstanzen. {I}.
\newblock \emph{Ann. Phys.}, 416:\penalty0 636--664, 1935.

\bibitem[Newman and Tobias(1962)]{newman1962}
J.~S. Newman and C.~W. Tobias.
\newblock Theoretical analysis of current distribution in porous electrodes.
\newblock \emph{J. Electrochem. Soc.}, 109:\penalty0 1183--1191, 1962.

\bibitem[Johnson et~al.(1986)Johnson, Koplik, and Schwartz]{johnson1986}
D.~L. Johnson, J.~Koplik, and L.~M. Schwartz.
\newblock New pore-size parameter characterizing transport in porous media.
\newblock \emph{Phys. Rev. Lett.}, 57:\penalty0 2564--2567, 1986.

\bibitem[Torquato(2002)]{torquato2002}
S.~Torquato.
\newblock \emph{Random Heterogeneous Materials: Microstructure and Macroscopic
  Properties}.
\newblock Springer, New York, 2002.

\bibitem[von Helmholtz(1879)]{helmholtz1879}
H.~von Helmholtz.
\newblock Studien \"{u}ber electrische {G}renzschichten.
\newblock \emph{Ann. Phys.}, 243:\penalty0 337--382, 1879.

\bibitem[Gouy(1910)]{gouy1910}
G.~Gouy.
\newblock Sur la constitution de la charge \'{e}lectrique \`{a} la surface d'un
  \'{e}lectrolyte.
\newblock \emph{J. Phys. Theor. Appl.}, 9:\penalty0 457--468, 1910.

\bibitem[Chapman(1913)]{chapman1913}
D.~L. Chapman.
\newblock A contribution to the theory of electrocapillarity.
\newblock \emph{Philos. Mag.}, 25:\penalty0 475--481, 1913.

\bibitem[Stern(1924)]{stern1924}
O.~Stern.
\newblock Zur {T}heorie der elektrolytischen {D}oppelschicht.
\newblock \emph{Z. Elektrochem.}, 30:\penalty0 508--516, 1924.

\bibitem[von Smoluchowski(1903)]{smoluchowski1903}
M.~von Smoluchowski.
\newblock Contribution \`{a} la th\'{e}orie de l'endosmose \'{e}lectrique et de
  quelques ph\'{e}nom\`{e}nes corr\'{e}latifs.
\newblock \emph{Bull. Int. Acad. Sci. Cracovie}, 8:\penalty0 182--200, 1903.

\bibitem[Bikerman(1933)]{bikerman1933}
J.~J. Bikerman.
\newblock Ionentheorie der {E}lektrosmose, der {S}tr\"{o}mungsstr\"{o}me und
  der {O}berfl\"{a}chenleitf\"{a}higkeit.
\newblock \emph{Z. Phys. Chem. A}, 163:\penalty0 378--394, 1933.

\bibitem[Teorell(1935)]{teorell1935}
T.~Teorell.
\newblock An attempt to formulate a quantitative theory of membrane
  permeability.
\newblock \emph{Proc. Soc. Exp. Biol. Med.}, 33:\penalty0 282--285, 1935.

\bibitem[Meyer and Sievers(1936)]{meyer1936}
K.~H. Meyer and J.-F. Sievers.
\newblock La perm\'{e}abilit\'{e} des membranes {I}.
\newblock \emph{Helv. Chim. Acta}, 19:\penalty0 649--664, 1936.

\bibitem[Rice and Whitehead(1965)]{rice1965}
C.~L. Rice and R.~Whitehead.
\newblock Electrokinetic flow in a narrow cylindrical capillary.
\newblock \emph{J. Phys. Chem.}, 69:\penalty0 4017--4024, 1965.

\bibitem[Gross and Osterle(1968)]{gross1968}
R.~J. Gross and J.~F. Osterle.
\newblock Membrane transport characteristics of ultrafine capillaries.
\newblock \emph{J. Chem. Phys.}, 49:\penalty0 228--234, 1968.

\bibitem[Fair and Osterle(1971)]{fair1971}
J.~C. Fair and J.~F. Osterle.
\newblock Reverse electrodialysis in charged capillary membranes.
\newblock \emph{J. Chem. Phys.}, 54:\penalty0 3307--3316, 1971.

\bibitem[Prieve et~al.(1984)Prieve, Anderson, Ebel, and Lowell]{prieve1984}
D.~C. Prieve, J.~L. Anderson, J.~P. Ebel, and M.~E. Lowell.
\newblock Motion of a particle generated by chemical gradients. {P}art 2.
  {E}lectrolytes.
\newblock \emph{J. Fluid Mech.}, 148:\penalty0 247--269, 1984.

\bibitem[Peters et~al.(2016)Peters, van Roij, Bazant, and
  Biesheuvel]{peters2016}
P.~B. Peters, R.~van Roij, M.~Z. Bazant, and P.~M. Biesheuvel.
\newblock Analysis of electrolyte transport through charged nanopores.
\newblock \emph{Phys. Rev. E}, 93:\penalty0 053108, 2016.

\bibitem[de~Levie(1963)]{delevie1963}
R.~de~Levie.
\newblock On porous electrodes in electrolyte solutions.
\newblock \emph{Electrochim. Acta}, 8:\penalty0 751--780, 1963.

\bibitem[Biesheuvel and Bazant(2010)]{biesheuvel2010}
P.~M. Biesheuvel and M.~Z. Bazant.
\newblock Nonlinear dynamics of capacitive charging and desalination by porous
  electrodes.
\newblock \emph{Phys. Rev. E}, 81:\penalty0 031502, 2010.

\bibitem[Overbeek(1952)]{overbeek1952}
J.~Th.~G. Overbeek.
\newblock Electrokinetic phenomena.
\newblock In H.~R. Kruyt, editor, \emph{Colloid Science}, volume~1. Elsevier,
  Amsterdam, 1952.

\bibitem[Morrison(1970)]{morrison1970}
F.~A. Morrison.
\newblock Electrophoresis of a particle of arbitrary shape.
\newblock \emph{J. Colloid Interface Sci.}, 34:\penalty0 210--214, 1970.

\bibitem[Cummings et~al.(2000)Cummings, Griffiths, Nilson, and
  Paul]{cummings2000}
E.~B. Cummings, S.~K. Griffiths, R.~H. Nilson, and P.~H. Paul.
\newblock Conditions for similitude between the fluid velocity and electric
  field in electroosmotic flow.
\newblock \emph{Anal. Chem.}, 72:\penalty0 2526--2532, 2000.

\bibitem[Coelho et~al.(1996)Coelho, Shapiro, Thovert, and Adler]{coelho1996}
D.~Coelho, M.~Shapiro, J.~F. Thovert, and P.~M. Adler.
\newblock Electroosmotic phenomena in porous media.
\newblock \emph{J. Colloid Interface Sci.}, 181:\penalty0 169--190, 1996.

\bibitem[Gupta et~al.(2008)Gupta, Coelho, and Adler]{gupta2008}
A.~Gupta, D.~Coelho, and P.~M. Adler.
\newblock Universal electro-osmosis formulae for porous media.
\newblock \emph{J. Colloid Interface Sci.}, 319:\penalty0 549--554, 2008.

\bibitem[Revil and Leroy(2004)]{revil2004}
A.~Revil and P.~Leroy.
\newblock Constitutive equations for ionic transport in porous shales.
\newblock \emph{J. Geophys. Res.}, 109:\penalty0 B03208, 2004.

\bibitem[Alizadeh and Mani(2017)]{alizadeh2017a}
S.~Alizadeh and A.~Mani.
\newblock Multiscale model for electrokinetic transport in networks of pores,
  part {I}: model derivation.
\newblock \emph{Langmuir}, 33:\penalty0 6205--6219, 2017.

\bibitem[Alizadeh et~al.(2019)Alizadeh, Bazant, and Mani]{alizadeh2019}
S.~Alizadeh, M.~Z. Bazant, and A.~Mani.
\newblock Impact of network heterogeneity on electrokinetic transport in porous
  media.
\newblock \emph{J. Colloid Interface Sci.}, 553:\penalty0 451--464, 2019.

\bibitem[Henrique et~al.(2024)Henrique, \.{Z}uk, and Gupta]{henrique2024}
F.~Henrique, P.~J. \.{Z}uk, and A.~Gupta.
\newblock A network model to predict ionic transport in porous materials.
\newblock \emph{Proc. Natl. Acad. Sci. U.S.A.}, 121:\penalty0 e2401656121,
  2024.

\bibitem[Obliger et~al.(2014)Obliger, Jardat, Coelho, B\'{e}kri, and
  Rotenberg]{obliger2014}
A.~Obliger, M.~Jardat, D.~Coelho, S.~B\'{e}kri, and B.~Rotenberg.
\newblock Pore network model of electrokinetic transport through charged porous
  media.
\newblock \emph{Phys. Rev. E}, 89:\penalty0 043013, 2014.

\bibitem[Looker and Carnie(2006)]{looker2006}
J.~R. Looker and S.~L. Carnie.
\newblock Homogenization of the ionic transport equations in periodic porous
  media.
\newblock \emph{Transp. Porous Media}, 65:\penalty0 107--131, 2006.

\bibitem[Moyne and Murad(2006)]{moyne2006}
C.~Moyne and M.~A. Murad.
\newblock A two-scale model for coupled electro-chemo-mechanical phenomena and
  {O}nsager's reciprocity relations in expansive clays: {I} homogenization
  analysis.
\newblock \emph{Transp. Porous Media}, 62:\penalty0 333--380, 2006.

\bibitem[Allaire et~al.(2010)Allaire, Mikeli\'{c}, and Piatnitski]{allaire2010}
G.~Allaire, A.~Mikeli\'{c}, and A.~Piatnitski.
\newblock Homogenization of the linearized ionic transport equations in rigid
  periodic porous media.
\newblock \emph{J. Math. Phys.}, 51:\penalty0 123103, 2010.

\bibitem[Schmuck and Bazant(2015)]{schmuck2015}
M.~Schmuck and M.~Z. Bazant.
\newblock Homogenization of the {P}oisson--{N}ernst--{P}lanck equations for ion
  transport in charged porous media.
\newblock \emph{SIAM J. Appl. Math.}, 75:\penalty0 1369--1401, 2015.

\bibitem[Onsager(1931)]{onsager1931}
L.~Onsager.
\newblock Reciprocal relations in irreversible processes. {I}.
\newblock \emph{Phys. Rev.}, 37:\penalty0 405--426, 1931.

\bibitem[Mosser et~al.(2017)Mosser, Dubrule, and Blunt]{mosser2017}
L.~Mosser, O.~Dubrule, and M.~J. Blunt.
\newblock Reconstruction of three-dimensional porous media using generative
  adversarial neural networks.
\newblock \emph{Phys. Rev. E}, 96:\penalty0 043309, 2017.

\bibitem[Tang et~al.(2025)Tang, Armstrong, Mostaghimi, Niu, Meyer, Zhao,
  Finegan, Popeil, Singh, Menke, Patsoukis~Dimou, Bultreys, Mascini,
  Knackstedt, and Wang]{tang2025}
K.~Tang, R.~T. Armstrong, P.~Mostaghimi, Y.~Niu, Q.~Meyer, C.~Zhao, D.~P.
  Finegan, M.~Popeil, K.~Singh, H.~P. Menke, A.~Patsoukis~Dimou, T.~Bultreys,
  A.~Mascini, M.~Knackstedt, and Y.~D. Wang.
\newblock Scaling deep learning for material imaging with a pseudo 3{D} model
  for domain transfer.
\newblock \emph{Nat. Commun.}, 16:\penalty0 11293, 2025.

\bibitem[Walker and Glover(2018)]{walker2018}
E.~Walker and P.~W.~J. Glover.
\newblock Measurements of the relationship between microstructure, p{H}, and
  the streaming and zeta potentials of sandstones.
\newblock \emph{Transp. Porous Media}, 121:\penalty0 183--206, 2018.

\bibitem[Gelde et~al.(2021)Gelde, Cuevas, and Benavente]{gelde2021}
L.~Gelde, A.~L. Cuevas, and J.~Benavente.
\newblock Influence of pore-size/porosity on ion transport and static
  {BSA}-fouling for {TiO}$_2$-covered nanoporous alumina membranes.
\newblock \emph{Appl. Sci.}, 11:\penalty0 5687, 2021.

\bibitem[Behrens and Grier(2001)]{behrens2001}
S.~H. Behrens and D.~G. Grier.
\newblock The charge of glass and silica surfaces.
\newblock \emph{J. Chem. Phys.}, 115:\penalty0 6716--6721, 2001.

\bibitem[Thanh(2018)]{thanh2018}
L.~D. Thanh.
\newblock Streaming potential and zeta potential measurements in porous rocks.
\newblock \emph{J. Geosci. Environ. Prot.}, 6:\penalty0 89--100, 2018.

\bibitem[Santiago et~al.(2013)Santiago, Pagay, and Stroock]{santiago2013}
M.~Santiago, V.~Pagay, and A.~D. Stroock.
\newblock Impact of electroviscosity on the hydraulic conductance of the
  bordered pit membrane: a theoretical investigation.
\newblock \emph{Plant Physiol.}, 163:\penalty0 999--1011, 2013.

\bibitem[Kilic et~al.(2007)Kilic, Bazant, and Ajdari]{kilic2007}
M.~S. Kilic, M.~Z. Bazant, and A.~Ajdari.
\newblock Steric effects in the dynamics of electrolytes at large applied
  voltages. {I}. {D}ouble-layer charging.
\newblock \emph{Phys. Rev. E}, 75:\penalty0 021502, 2007.

\bibitem[Bazant et~al.(2011)Bazant, Storey, and Kornyshev]{bazant2011}
M.~Z. Bazant, B.~D. Storey, and A.~A. Kornyshev.
\newblock Double layer in ionic liquids: overscreening versus crowding.
\newblock \emph{Phys. Rev. Lett.}, 106:\penalty0 046102, 2011.

\bibitem[Gupta et~al.(2020)Gupta, Govind~Rajan, Carter, and
  Stone]{gupta2020prl2}
A.~Gupta, A.~Govind~Rajan, E.~A. Carter, and H.~A. Stone.
\newblock Ionic layering and overcharging in electrical double layers in a
  {P}oisson--{B}oltzmann model.
\newblock \emph{Phys. Rev. Lett.}, 125:\penalty0 188004, 2020.

\bibitem[Chmiola et~al.(2006)Chmiola, Yushin, Gogotsi, Portet, Simon, and
  Taberna]{chmiola2006}
J.~Chmiola, G.~Yushin, Y.~Gogotsi, C.~Portet, P.~Simon, and P.~L. Taberna.
\newblock Anomalous increase in carbon capacitance at pore sizes less than 1
  nanometer.
\newblock \emph{Science}, 313:\penalty0 1760--1763, 2006.

\bibitem[Kavokine et~al.(2021)Kavokine, Netz, and Bocquet]{kavokine2021}
N.~Kavokine, R.~R. Netz, and L.~Bocquet.
\newblock Fluids at the nanoscale: from continuum to subcontinuum transport.
\newblock \emph{Annu. Rev. Fluid Mech.}, 53:\penalty0 377--410, 2021.

\bibitem[Sudhakar et~al.(2025)Sudhakar, Gupta, and Govind~Rajan]{sudhakar2025}
H.~R. Sudhakar, A.~Gupta, and A.~Govind~Rajan.
\newblock Near-electrode anion dehydration and field-dependent dielectric
  response govern double layer capacitance.
\newblock \emph{Phys. Rev. E}, 112:\penalty0 055503, 2025.

\bibitem[Henrique and Gupta(2025)]{henrique2025}
F.~Henrique and A.~Gupta.
\newblock Parallel {W}arburg elements describe ionic transport in nanopores.
\newblock \emph{PRX Energy}, 4:\penalty0 023009, 2025.

\bibitem[Mirzadeh et~al.(2014)Mirzadeh, Gibou, and Squires]{mirzadeh2014}
M.~Mirzadeh, F.~Gibou, and T.~M. Squires.
\newblock Enhanced charging kinetics of porous electrodes: surface conduction
  as a short-circuit mechanism.
\newblock \emph{Phys. Rev. Lett.}, 113:\penalty0 097701, 2014.

\bibitem[Ganguly and Gupta(2026)]{ganguly2026shape}
A.~Ganguly and A.~Gupta.
\newblock Shape-dependence of electrophoretic mobility: an {AI}-assisted
  perturbation analysis.
\newblock \emph{J. Fluid Mech.}, 1041:\penalty0 A14, 2026.

\bibitem[Gupta(2026)]{gupta2026ai}
A.~Gupta.
\newblock {AI}-assisted analytical theory in soft matter and multiphysics: new
  results and lessons from diffusiophoresis and bipolar membranes.
\newblock arXiv:2609.23930, 2026.

\end{thebibliography}

\end{document}